\documentclass[trackchanges]{aastex701}

\begin{document}

\title{Short-GRB-like Emission Episodes in Long Gamma-Ray Bursts:
Implications for the Amati Classification}

\author[orcid=0000-0002-0823-4317]{An Li}
\affiliation{School of Physics and Astronomy,
Beijing Normal University, Beijing 100875, China}
\affiliation{Institute for Frontier in Astronomy and Astrophysics,
Beijing Normal University, Beijing 102206, China}
\email[hide]{anli@mail.bnu.edu.cn}

\author[orcid=0000-0003-2516-6288]{He Gao}
\affiliation{School of Physics and Astronomy,
Beijing Normal University, Beijing 100875, China}
\affiliation{Institute for Frontier in Astronomy and Astrophysics,
Beijing Normal University, Beijing 102206, China}
\email[]{gaohe@bnu.edu.cn}

\begin{abstract}
Short and long gamma-ray bursts (GRBs) occupy different regions of the $E_{p,z}$--$E_{\mathrm{iso}}$ (Amati) plane, a separation often used to infer their progenitors. We search for emission episodes within long GRBs that share the prompt properties of short bursts. Starting from 275 \textit{Fermi}/GBM GRBs with measured redshifts, we identify emission peaks using Bayesian blocks and analyze their time-resolved spectra. We find 129 episodes in 36 long GRBs within the $1\sigma$ band of the short-GRB Amati relation. Most have higher rest-frame spectral peak energies than their integrated parent bursts. For the 54 episodes with measurable spectral lags, the lag distribution more closely resembles the adopted short-GRB sample than the long-GRB sample, further supporting their short-GRB-like prompt properties. The selected episodes occur across the prompt-emission phase of their parent long GRBs. Thus, spectral and timing properties commonly associated with short GRBs can also occur within long events. These results limit a unique correspondence between Amati-plane classification and progenitor type. They are consistent with variations in the radiating outflow, potentially including its magnetization, contributing to the observed separation between the short- and long-GRB populations.
\end{abstract}


\section{Introduction}
\label{sec:intro}

Gamma-ray bursts (GRBs) are traditionally divided into long, soft and short, hard events in the duration--hardness plane \citep{kouveliotou1993}. Long GRBs are generally associated with massive-star collapse, whereas short GRBs are generally associated with compact-object mergers. The strongest evidence comes from observed counterparts. Supernova associations such as GRB~980425/SN~1998bw and GRB~030329/SN~2003dh establish a massive-star origin for some long GRBs \citep{galama1998,hjorth2003,woosley2006,macfadyen1999}. The joint detection of GW170817, GRB~170817A, and the kilonova AT2017gfo directly links a short GRB to a binary neutron-star merger \citep{abbott2017,cowperthwaite2017,goldstein2017}.

However the duration alone does not determine the progenitor. GRB~060614 was a long burst without an accompanying bright supernova \citep{dellavalle2006,fynbo2006,gehrels2006}. GRB~211211A and GRB~230307A had long prompt emission but kilonova signatures supporting merger origins \citep{rastinejad2022,troja2022,yang2022,levan2024}, whereas the short GRB~200826A was associated with a collapsar \citep{ahumada2021}. The Type~I and Type~II terminology was introduced to distinguish merger and massive-star origins using several observational criteria \citep{zhang2009}. These physical categories differ from the empirical short/long classification. For most bursts, no diagnostic counterpart is detected. Host-galaxy properties and the burst's location within its host can help constrain the origin, but do not uniquely identify the progenitor \citep{fruchter2006,berger2014,fongberger2013}. When these observations are unavailable, progenitor estimates often rely on the prompt emission.

One commonly used diagnostic is the relation between the rest-frame spectral peak energy, $E_{p,z}$, and the isotropic-equivalent radiated energy, $E_{\mathrm{iso}}$ \citep{amati2002,amati2006}. Short and long GRBs occupy offset regions of this Amati plane \citep{minaev2020,bernardini2015}. A long burst in the short-GRB region, especially one with a small spectral lag, may therefore be considered a merger candidate. This interpretation associates the empirical separation with a difference in progenitor type, although many bursts in the reference samples lack independent evidence for their origins. The two Amati regions are consequently not equivalent to physically established Type~I and Type~II populations. Both $E_{p,z}$ and spectral lag depend on the emission process and may also reflect differences in the radiating outflow.

Time-resolved observations can reveal such differences within a single event. Long-GRB light curves often contain several pulses whose spectral shapes and peak energies evolve \citep{ford1995,preece2000,poolakkil2021}. Their integrated spectra combine the emission from these pulses and can differ substantially from the spectra of individual episodes. Different episodes may even occupy different Amati regions, as reported for GRB~160425A \citep{2026arXiv260328699L}. Short-GRB-like episodes embedded in long bursts would indicate that the prompt signatures associated with the two duration classes can coexist within one event.

Here we search for such episodes in \textit{Fermi}/GBM long GRBs with measured redshifts. We identify emission peaks and select those within the short-GRB Amati band. We then examine whether their spectral lags also resemble those of short GRBs and characterize their occurrence times, fluxes, and durations. Throughout this paper, ``short-GRB-like'' denotes episodes selected by their Amati-plane positions. Their spectral lags provide further evidence for this phenomenological characterization. The term does not assign a progenitor or identify an episode as a separate burst. Section~\ref{sec:methods} describes the analysis, Section~\ref{sec:results} presents the results, and Section~\ref{sec:discussion} discusses their implications.

\section{Data and Methods}
\label{sec:methods}

\subsection{Sample and Data Preparation}

We cross-matched the \textit{Fermi} Gamma-ray Burst Monitor (GBM) catalog \citep{meegan2009,vonkienlin2020} with redshifts reported through the General Coordinates Network before March 2026. This yielded an initial sample of 275 GRBs, including 241 long GRBs according to the 2~s duration criterion. For each burst, we downloaded time-tagged event data and response files for the two NaI detectors and one BGO detector with the strongest source signals. The same detectors were used for all episodes of a given burst. Backgrounds were estimated from off-source intervals using a second-order polynomial and subtracted from the 50--300~keV light curves used to examine the burst structure. The nominal background intervals were $[-25,-5]$~s relative to the GBM trigger and from 10 to 30~s after the end of the last selected episode of the same burst, restricted to the available data coverage.

We retained only bursts for which the signal-bearing interval identified by Bayesian blocks had a signal-to-noise ratio greater than 5 and permitted the identification of at least three episodes. These criteria ensured sufficient counts and temporal structure for time-resolved spectroscopy.

\subsection{Segmentation and Peak Selection}

In signal part, we used Bayesian blocks again to divide each light curve into intervals of approximately constant count rate \citep{scargle1998,scargle2013}. We adopted a prior of $p\simeq0.05$ and a second-order polynomial noise estimator. Combining blocks with similar mean rates and were separated by less than 0.3~s were merged before peak identification. A candidate peak block was required to exceed both neighboring blocks by at least twice the adopted noise measure. Where a two-sided comparison was unavailable, we instead required an excess of at least five times the background noise. Blocks below the two-noise threshold were treated as gaps. We visually inspected all candidates and removed 23 intervals that lacked a clear peak or had ambiguous gap boundaries. This procedure excluded all short GRBs from the final episodes sample. The retained peak intervals are hereafter referred to as episodes.

\subsection{Spectral Analysis}

We jointly fitted the NaI (8--1000~keV) and BGO (300--40000~keV) count spectra of each episode by forward-folding photon models through the detector responses, with the estimated backgrounds included. We considered the Band function \citep{band1993}, an exponentially cutoff power law (CPL), and a simple power law (PL). The photon spectrum $N(E)$ has units of photons~cm$^{-2}$~s$^{-1}$~keV$^{-1}$, and the pivot energy was fixed to $E_*=100$~keV.

For the Band function, the low-energy branch is
\begin{equation}
N(E)=A
\left(\frac{E}{E_*}\right)^\alpha
\exp\left(-\frac{E}{E_0}\right),
\qquad E<E_b,
\label{eq:band_low}
\end{equation}
and the high-energy branch is
\begin{equation}
N(E)=A C_{\mathrm B}
\left(\frac{E}{E_*}\right)^\beta,
\qquad E\geq E_b,
\label{eq:band_high}
\end{equation}
where the continuity factor is
\begin{equation}
C_{\mathrm B}=
\left[\frac{(\alpha-\beta)E_0}{E_*}\right]^{\alpha-\beta}
\exp(\beta-\alpha).
\label{eq:band_norm}
\end{equation}
The break energy and the $\nu F_\nu$ peak energy are, respectively,
\begin{equation}
E_b=(\alpha-\beta)E_0,
\qquad
E_p=(2+\alpha)E_0,
\label{eq:band_peak}
\end{equation}
where $\alpha$ and $\beta$ are the low- and high-energy photon indices, and $A$ is the normalization.

The CPL model is
\begin{equation}
N_{\mathrm{CPL}}(E)=
A_C\left(\frac{E}{E_*}\right)^{\alpha_C}
\exp\left[-\frac{(2+\alpha_C)E}{E_p}\right],
\label{eq:cpl}
\end{equation}
and the PL model is
\begin{equation}
N_{\mathrm{PL}}(E)=
A_{\mathrm{PL}}
\left(\frac{E}{E_*}\right)^\Gamma,
\label{eq:pl}
\end{equation}
where $\Gamma$ is the photon index.

Given the high photon counts, we adopted $\chi^2$ as the fit statistic. All fits were performed with the Gamma-ray Data Tools (GDT \cite{GDT-Core}, \cite{GDT-Fermi}). The detector normalization factors were fixed to unity because the corresponding corrections were already incorporated in the response files. Models were compared using the Bayesian information criterion,$\mathrm{BIC}=k\ln n+\chi^2$, where $k$ is the number of free parameters and $n$ is the number of data bins; the model with the smallest BIC was preferred.

Only Band or CPL fits yielding a constrained $\nu F_\nu$ peak were used in the Amati selection. PL fits provide no spectral peak and were therefore excluded from the energy-based selection. Parameter estimates reaching the upper fitting bound were not accepted. If none of the three models could describe the spectrum, the episode was also excluded (e.g., two episodes from GRB~090902B). A peaked model was accepted as reliable only if it improved the BIC relative to the PL model by at least 5. In total, we excluded 25 episodes from the initial segment sample.

\subsection{Spectral Lags}
\label{sec:spectral_lags}

We measured spectral lags for the selected time-resolved episodes using time-tagged event (TTE) data from the \textit{Fermi}/GBM NaI detectors. Following the fixed-band approach adopted for the reference GRB samples \citep{xiao2022}, we defined the soft and hard bands in the source rest frame as$S_z=15\text{--}70~{\rm keV},\ H_z=120\text{--}250~{\rm keV}$. For a burst at redshift $z$, the corresponding observer-frame bands are $S_z/(1+z)$ and $H_z/(1+z)$. The channel-to-energy conversion was taken from the {\tt EBOUNDS} extension of each TTE file, and all channels whose energy intervals overlapped the target bands were included. For each episode, events from the NaI detectors used in its spectral analysis were combined to construct soft- and hard-band light curves on the same time bin size.

Let $\Delta t_{\rm episode}=t_1-t_0$ denote the duration of a episode. The initial light-curve bin width was chosen to give approximately 128 bins per episode, but was restricted to the range 0.016--0.064~s:
\begin{equation}
\delta t={\rm clip}\!\left(
\frac{\Delta t_{\rm episode}}{128},
0.016~{\rm s},0.064~{\rm s}\right).
\end{equation}
We required at least $\max(8,4M_{\Delta t})$ time bins and at least 10 raw counts in each energy band before attempting a lag measurement. For our adopted $M_{\Delta t}=4$, this corresponds to a minimum of 16 time bins. Spectral lags were measured with the Li cross-correlation function (Li-CCF) and it was detailed described in Ref(\cite{li2004,xiao2021}). 
% Starting from the light curves with resolution $\delta t$, we constructed phase-offset light curves rebinned to a coarser resolution $M_{\Delta t}\delta t$, with $M_{\Delta t}=4$, and combined the correlations of the phase-decimated light-curve pairs on the original $\delta t$ grid. This procedure retains the timing information of the initial light curves while making use of the different binning phases. The lag was read directly from the location of the maximum of the combined correlation function. No parabolic, polynomial, or other functional fit was applied to locate the Li-CCF peak. For a episode of duration $\Delta t_{\rm episode}$, the peak search was restricted to
% \begin{equation}
% |\tau_{\rm obs}|\leq
% \min\!\left(2.0~{\rm s},\,0.5\Delta t_{\rm episode}\right).
% \end{equation}
We define a positive lag as the soft band arriving later. The Li-CCF array was rescaled by its largest positive value.

The lag uncertainties were estimated using 500 Monte Carlo realizations per episode. In each realization, the total source-plus-background count in every time bin was independently resampled from a Poisson distribution whose mean was the observed count in that bin. The fixed background model was then subtracted. We additionally drew $n$ time bins with replacement from the $n$ available bins and restored their original temporal ordering before recalculating the correlation function. A realization contributed to the lag distribution only if it produced a finite Li-CCF lag and a conventional Pearson-normalized CCF peak of at least 0.2. The conventional CCF was used only for this quality selection, not for the quoted lag. The final lag and its $1\sigma$ uncertainty were taken to be the mean and standard deviation of the accepted Li-CCF lag distribution. Fewer than 20 accepted realizations were considered insufficient to define a lag measurement.

An episode was retained for the subsequent lag analysis only if it satisfied all of the following reliability criteria: (i) a finite lag was obtained; (ii) more than $90\%$ of the Monte Carlo realizations were accepted; (iii) the lag uncertainty satisfied both $\sigma_\tau<0.5\Delta t_{\rm episode}$ and $\sigma_\tau\leq1$~s; (iv) the conventional CCF peak measured from the background-subtracted observed light curves was at least 0.3; and (v) the lower edge of the redshifted soft band above 8~keV in the observer frame. The last condition excludes episodes for which the target soft band lies below the adopted NaI low-energy selection threshold. Only measurements passing all of these criteria were included in the lag distributions and statistical comparisons.

\subsection{Energetics and Amati Selection}

For each episode with a constrained $E_p$, we calculated its rest-frame peak energy,
\begin{equation}
E_{p,z}=(1+z)E_p,
\label{eq:epz}
\end{equation}
and fluence,
\begin{equation}
S_\gamma=
\Delta t
\int_{1\,\mathrm{keV}/(1+z)}^{10^4\,\mathrm{keV}/(1+z)}
E N(E)\,\mathrm{d}E,
\label{eq:fluence}
\end{equation}
where $\Delta t$ is the episode duration and $N(E)$ is its best-fit time-averaged photon spectrum. The keV-to-erg conversion is included when evaluating $S_\gamma$. The integration limits correspond to a common rest-frame 1--$10^4$~keV band. The isotropic-equivalent radiated energy is
\begin{equation}
E_{\mathrm{iso}}=
\frac{4\pi D_L^2}{1+z}S_\gamma,
\label{eq:eiso}
\end{equation}
where $D_L$ is the luminosity distance. Here we use a flat $\rm \Lambda CDM$ with $\rm H_0= 67.8 km/s/Mpc$, $\Omega_m = 0.308$, $\Omega_\Lambda = 0.692$. We used the same definitions for the integrated parent spectra.

We write the reference Amati relations as
\begin{equation}
y=a_j+m_jx,
\label{eq:amati}
\end{equation}
where $x=\log_{10}[E_{\mathrm{iso}}/(10^{52}\,\mathrm{erg})]$, $y=\log_{10}(E_{p,z}/\mathrm{keV})$, and $j=\mathrm S$ or $\mathrm L$ denotes the short- or long-GRB reference sample. We adopt the calibration of \citet{liu2025_ep240315a}, who refitted the samples compiled by \citet{minaevpozanenko2020}:
\begin{equation}
(a_{\mathrm S},m_{\mathrm S})=(3.11,0.36),
\qquad
(a_{\mathrm L},m_{\mathrm L})=(2.48,0.39).
\label{eq:amati_coefficients}
\end{equation}
The published intrinsic scatter is measured perpendicular to each relation. Converting it to vertical scatter using $\sigma_{y,\mathrm{int},j}=\sigma_{\perp,\mathrm{int},j}\sqrt{1+m_j^2}$ gives 0.293~dex for the short-GRB relation and 0.259~dex for the long-GRB relation.

We selected episodes satisfying
\begin{equation}
\left|y-a_{\mathrm S}-m_{\mathrm S}x\right|\leq0.293.
\label{eq:selection}
\end{equation}
The selection uses the central measured coordinates and the intrinsic width of the short-GRB relation. Spectral lag was not used in the cut. The initial sample with folded spectrum, spectral lag and detailed light curve could be find in \url{https://www.scidb.cn/en/anonymous/f13cab0827256897255791fa91d02d17}

\section{Results}
\label{sec:results}

\subsection{Short-GRB-like Episodes in the Amati Plane}

\begin{figure}
\centering
\includegraphics[width=1.0\linewidth]{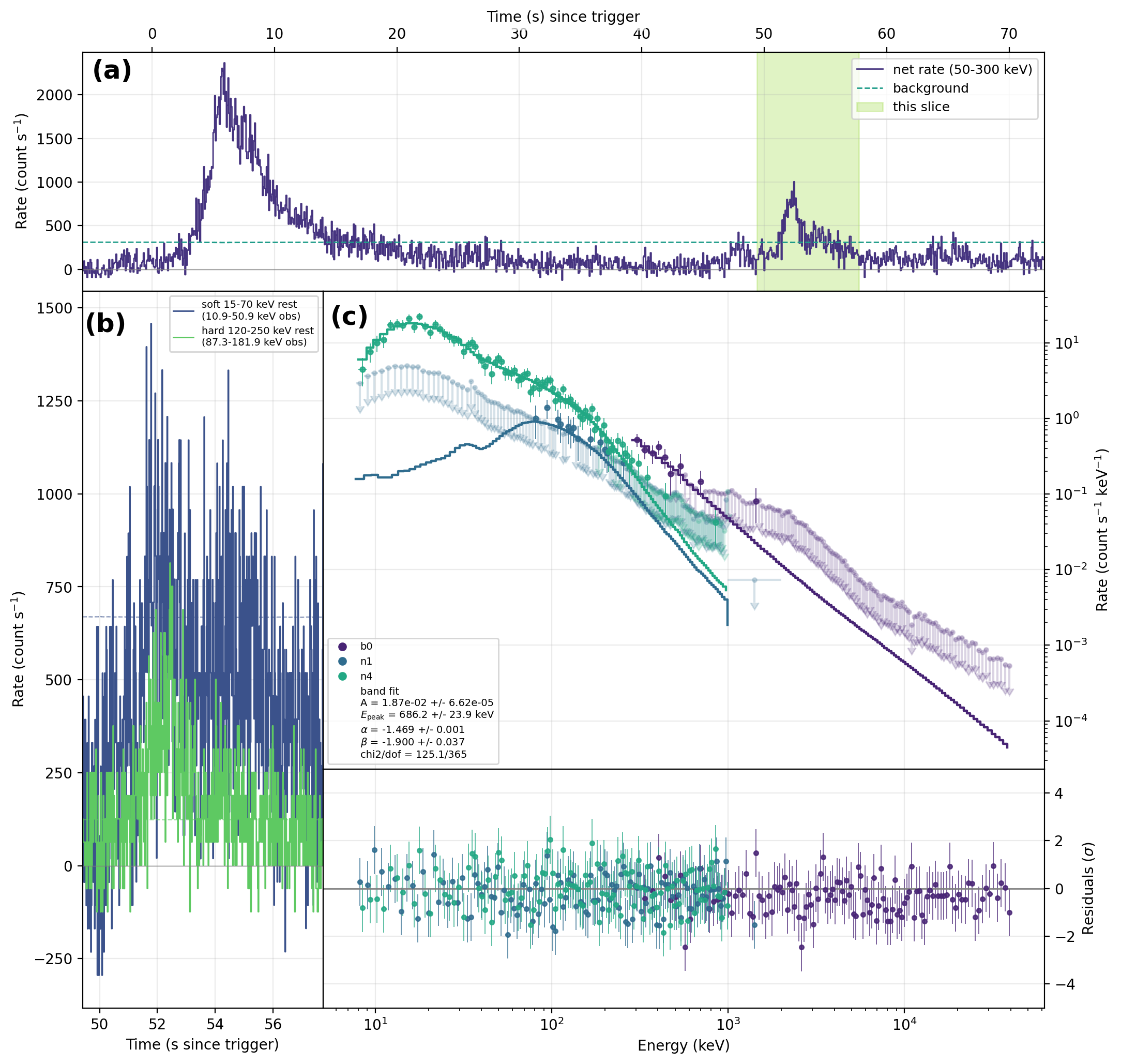}
\caption{
A selected short-GRB-like episode in GRB~250716A. (a) The 50--300~keV net count-rate light curve with 0.064~s bins. The selected interval is shaded green; the dashed line marks the background level. (b) The selected interval in the soft and hard bands, corresponding to rest-frame 15--70~keV and 120--250~keV, with 0.016~s bins. (c) Detector-count spectra, the best-fitting Band model, and residuals. Colors distinguish detectors.
}
\label{fig:example}
\end{figure}

The peak search yielded 871 candidates. After visual inspection and spectral-quality screening, 795 episodes remained: 613 fitted with Band, 145 with CPL, and 37 with PL. Applying the constrained-peak requirement and Equation~(\ref{eq:selection}) yielded 129 short-GRB-like episodes in 36 long GRBs. Figure~\ref{fig:example} shows the light curves, selected interval, and spectral fit for one episode.

\begin{figure}
\centering
\includegraphics[width=1.0\linewidth]{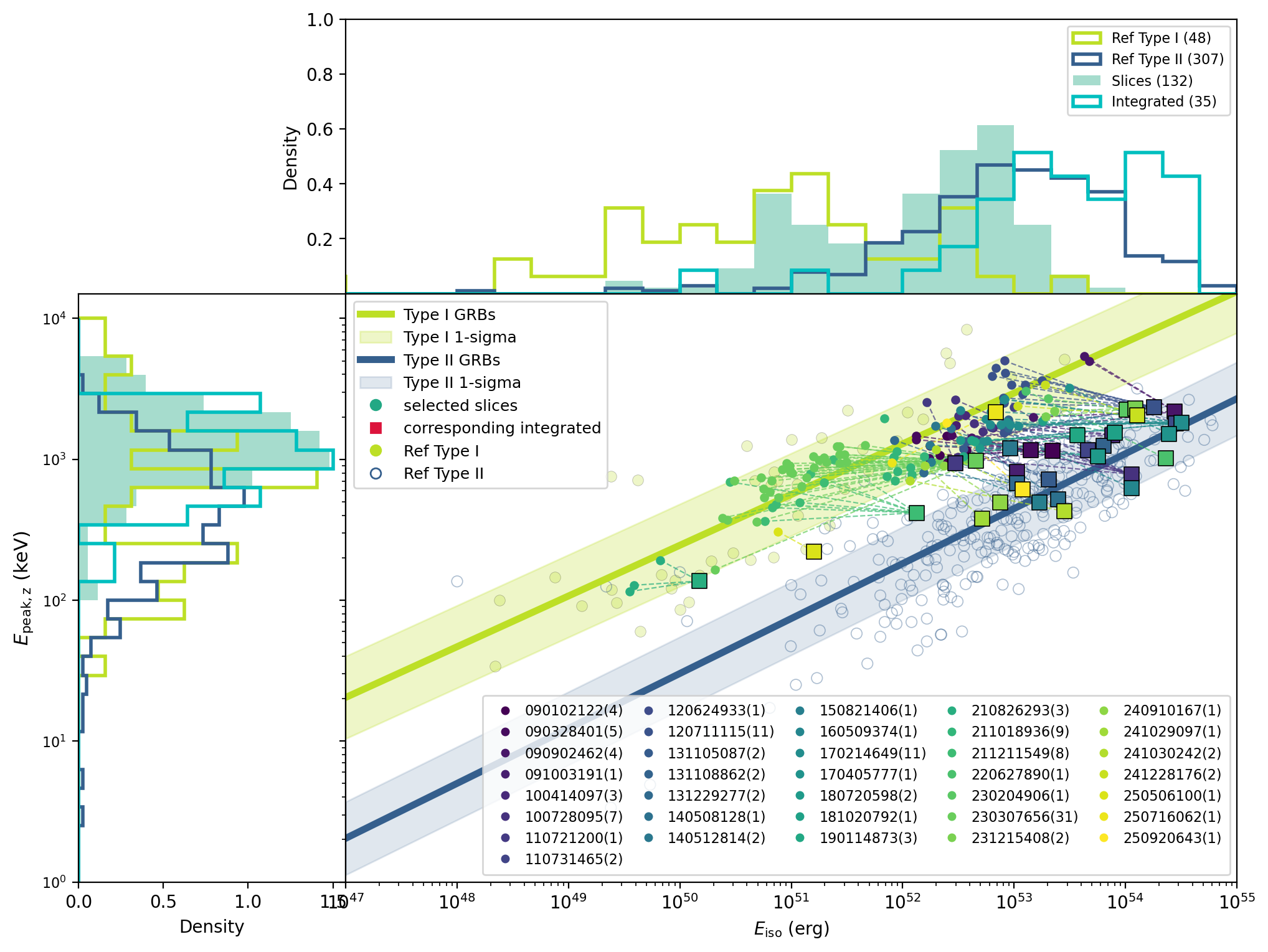}
\caption{
Selected episodes and their parent bursts in the $E_{p,z}$--$E_{\mathrm{iso}}$ plane. Green circles show the 129 short-GRB-like episodes; colored squares show the 36 integrated parent bursts. Dashed lines connect episodes to their parent measurements. Light-green filled circles and dark-blue open circles show the 48 short and 307 long reference GRBs, respectively. Solid lines and shaded regions indicate the reference relations and their $1\sigma$ bands. Marginal distributions are shown along the upper and left axes.
}
\label{fig:amati}
\end{figure}

Figure~\ref{fig:amati} compares the selected episodes and their integrated parent spectra with 48 short and 307 long reference GRBs. Every selected episode has lower $E_{\mathrm{iso}}$ than its parent burst, and most have higher $E_{p,z}$. Episodes within the short-GRB Amati band are present with the integrated spectra lie on the long-GRB branch.

The smaller $E_{\mathrm{iso}}$ follows from the limited fluence of each episode. The higher $E_{p,z}$ of most selected episodes indicates that their spectra are also harder than the integrated parent spectra. The episode-to-parent tracks therefore reflect both the shorter integration intervals and spectral evolution within the bursts.

\subsection{Spectral Lags of the Amati-selected Episodes}

\begin{figure}
\centering
\includegraphics[width=1.0\linewidth]{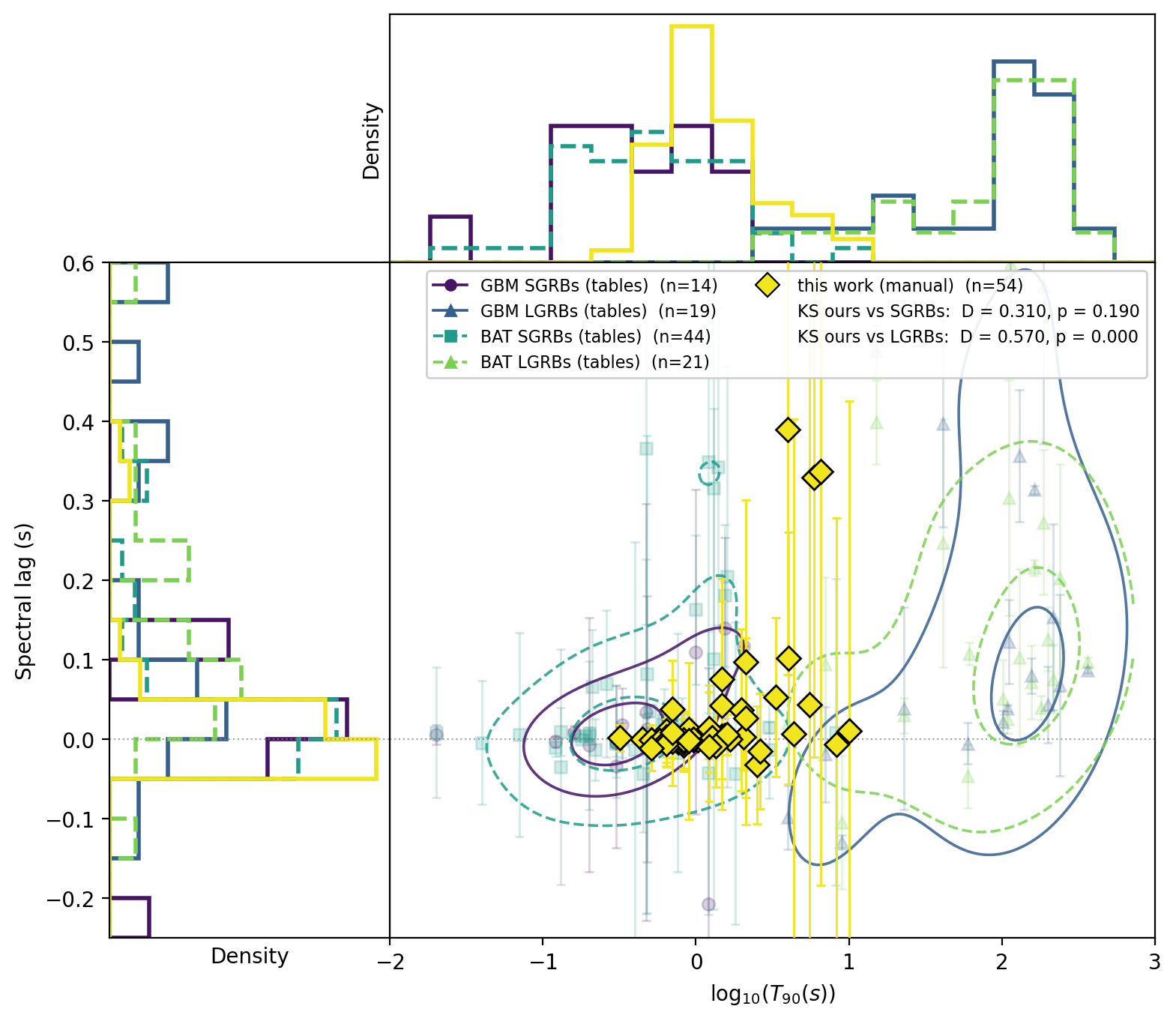}
\caption{
Spectral lags of the 54 Amati-selected episodes with reliable measurements (yellow diamonds), plotted with their duration. The GBM and BAT short- and long-GRB reference samples are distinguished as in the figure. Upper and left panels show the marginal distributions. KS distances compare the one-dimensional lag distributions.
}
\label{fig:lag}
\end{figure}

Reliable lags were obtained for 54 of the 129 Amati-selected episodes. Figure~\ref{fig:lag} compares their lags with the GBM and BAT measurements compiled by \citet{xiao2022}, comprising 58 short and 40 long GRBs. Each episode is plotted at its own duration $\Delta t_{\rm episode}=t_1-t_0$ because the overlapping effect make it hard to measure precise $T_{90}$ value for episodes. The lags reported for the episodes and the reference-sample comparisons are observer-frame quantities. 
% All values entering a given comparison were expressed using the same lag-sign convention, rest-frame energy-band definitions, and observer-frame time reference. The Monte Carlo uncertainties account for statistical fluctuations under our adopted binning prescription, but do not include possible systematic effects arising from differences in temporal resolution or correlation implementations among reference samples.

We quantified the agreement between the lag distributions using the two-sided Kolmogorov--Smirnov (KS) distance,
\begin{equation}
D_{\mathrm{KS}}=
\sup_\tau
\left|F_{\mathrm{episodes}}(\tau)-F_{\mathrm{ref}}(\tau)\right|,
\label{eq:ks}
\end{equation}
where $F$ is an empirical cumulative distribution. The distance is smaller relative to the short-GRB sample ($D=0.310$) than to the long-GRB sample ($D=0.570$). The Amati-selected episodes thus also resemble short GRBs in their spectral-lag distribution, further supporting their short-GRB-like prompt properties.

The comparison is subject to differences in instrumental bandpass, temporal resolution, and lag conventions \citep{norris2000,ukwatta2010,bernardini2015}. Multiple episodes from the same burst also share a common emission history. The quoted distances only describe the measured distributions, we did not treat the episodes as independent events.

\subsection{Occurrence Times, Fluxes, and Temporal Coverage}

\begin{figure}
\centering
\includegraphics[width=1.0\linewidth]{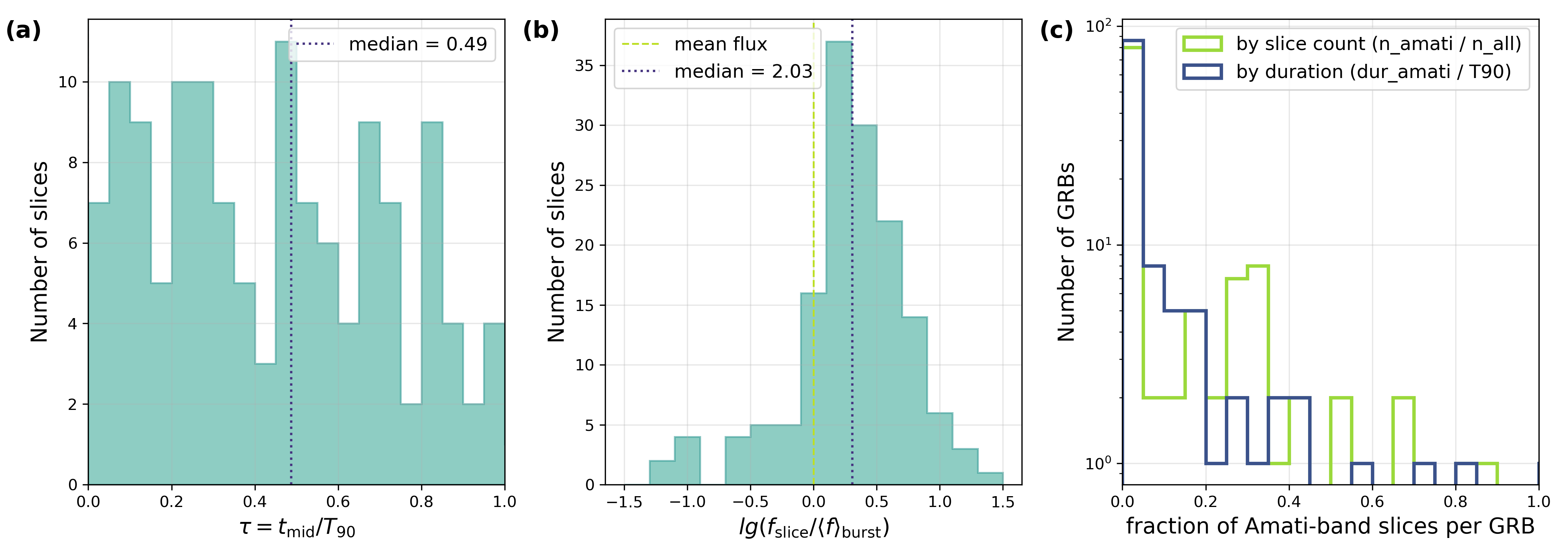}
\caption{
Timing, flux, and temporal coverage of selected episodes in parents whose integrated spectra lie on the long-GRB Amati branch. (a) Normalized occurrence time, $\tau=t_{\mathrm{mid}}/T_{90}$; the dotted line marks the median. (b) The logarithmic ratio of episode-averaged to burst-averaged flux. The dashed and dotted lines mark unity and the median ratio of 1.89, respectively. (c) Per-burst fractions by number, $n_{\mathrm{amati}}/n_{\mathrm{all}}$ (green), and duration, $\mathrm{dur}_{\mathrm{amati}}/T_{90}$ (blue).
}
\label{fig:time}
\end{figure}

For parent bursts whose integrated spectra lie on the long-GRB Amati branch, the selected episodes span a broad range of normalized occurrence times (Figure~\ref{fig:time}). The median is 0.48, with no obvious concentration at a common phase. Short-GRB-like episodes are therefore not confined to the beginning or end of the prompt emission.

The episode-averaged fluxes generally exceed the corresponding burst-averaged values, with a median ratio of 1.89. Their combined durations typically account for 0.1--0.2 of the parent $T_{90}$, or about 15\%. The selected episodes make up approximately 0.2 of the analyzed peaks by number. These fractions refer to bursts in which such episodes are detected.

The selected episodes are thus locally bright but occupy a limited fraction of the burst duration. Their short integration intervals account for their smaller radiated energies despite fluxes that often exceed the burst average.

\section{Discussion and Conclusions}
\label{sec:discussion}

Our time-resolved analysis identifies 129 episodes in 36 long GRBs within the short-GRB Amati band. Most have higher $E_{p,z}$ than their integrated parent bursts. The spectral-lag distribution of the 54 episodes with reliable measurements also more closely resembles the short-GRB reference sample, supporting the short-GRB-like characterization obtained from the Amati selection. In bursts whose integrated spectra lie on the long-GRB branch, these episodes occur across the prompt phase and typically occupy about 15\% of $T_{90}$. Short-GRB-like spectral and timing properties can therefore occur within events classified as long GRBs.

The coexistence of these properties within individual events limits the use of the Amati separation as a direct progenitor diagnostic. In particular, a location in the short-GRB region, even when accompanied by short-GRB-like spectral lags, does not by itself establish a merger origin for a long burst. The short- and long-GRB Amati relations describe empirical prompt-emission populations; identifying them with physical Type~I and Type~II populations requires additional evidence. Progenitor associations established through supernovae, kilonovae, or gravitational waves provide such evidence.

The Amati positions of individual episodes depend on both their spectra and integration intervals. An episode contains only part of the burst fluence and therefore has lower $E_{\mathrm{iso}}$, while spectral evolution changes $E_{p,z}$ relative to the integrated value. The observed overlap is consequently sensitive to how the emission is divided in time. It does not alone establish distinct radiation mechanisms or exclude a statistical dependence on progenitor type.

The short-GRB-like episodes identified within long bursts suggest that the Amati separation may partly reflect the physical conditions of the emitting jet. Variations in magnetization and baryon loading can affect particle acceleration, radiative efficiency, and the relative contributions of photospheric and optically thin emission. Magnetic dissipation and evolving outflow conditions can also produce changes in spectral peak energy and spectral lag \citep{zhangyan2011,uhmzhang2016}. These processes can operate within a single event, producing episodes with different prompt properties from the same progenitor. Although our analysis does not directly constrain jet composition, the observed overlap suggests that short and long GRBs may access similar radiation states. Their different Amati distributions may therefore reflect differences in how these states evolve and contribute to the total emission. Time-resolved comparisons within individual bursts offer a way to investigate whether the population-level Amati separation emerges from the physics of jet composition and energy dissipation.

\begin{acknowledgments}
This work was supported by the National Natural Science Foundation of China (Projects 12541304, 12373040), the National Key R\&D Program of China (grant Nos. 2024YFA1611703 and 2024YFA1611700) and the Fundamental Research Funds for the Central Universities.
\end{acknowledgments}

\bibliography{sample701}{}
\bibliographystyle{aasjournalv7}

\end{document}